%% file: main.tex
\documentclass{iopjournal}

\usepackage{hyperref}
\usepackage{graphicx}
\usepackage{siunitx}
\usepackage{xcolor}
\usepackage{xspace}
\usepackage{amsmath}
\usepackage{amssymb}
\usepackage{cite}
\usepackage{enumitem}
\usepackage{adjustbox}

\begin{document}
\articletype{}

\title{Permanent and time-varying tidal contributions to relativistic redshifts of atomic clocks on Earth
}

\author{
    I. Nosske$^{*}$\orcid{0000-0003-3622-4527},
    S. D\"orscher\orcid{0000-0002-3331-4001},
    K. Stahl\orcid{0009-0008-6095-3993},
    C. Lisdat\orcid{0000-0002-4705-8854}
}

\affil{Physikalisch-Technische Bundesanstalt, Bundesallee 100, 38116 Braunschweig, Germany}

\email{ingo.nosske@ptb.de}


\begin{abstract}
Correcting the rates of atomic clocks for relativistic redshifts is an established procedure in both frequency comparisons and the generation of coordinated timescales.
As optical atomic clocks now reach fractional uncertainties below $10^{-18}$, the effects of solid Earth tides are becoming increasingly relevant.
Relativistic redshifts relative to a conventional reference potential are often calculated using zero-tide gravity potentials, whose use to represent the gravity potential on Earth has been recommended by the International Association of Geodesy.
These potentials include the Earth's response to $W_\mathrm{pt}$, which denotes the permanent part of the tidal potential originating primarily from the Moon and the Sun, but exclude $W_\mathrm{pt}$ itself.
On Earth, the fractional redshift caused by $W_\mathrm{pt}$ depends on latitude and varies by about $3 \times 10^{-17}$ from the equator to the poles, which is substantial compared to the uncertainties of state-of-the-art optical clocks.
We discuss implications regarding optical clock comparisons in Europe.
While this fact has been overlooked by parts of the time and frequency metrology community to date, this additional constant redshift contribution is relevant for comparisons of distant, state-of-the-art optical clocks and will become relevant for future coordinated timescales based on optical clocks.
We also investigate the impact of time-varying tidal potentials, which induce redshift variations of several $10^{-17}$ that may remain non-negligible even when averaged over continuous data sets spanning a week or longer.
\end{abstract}

\section{Introduction}
Relativistic time dilation due to the gravity potential $W$ affects the frequencies of Earth-fixed atomic clocks that a common observer sees and therefore needs to be taken into account when the frequencies of clocks are compared.
In the weak-field limit of Earth, the frequency ratio of two clocks experiences a fractional relativistic redshift (RRS)
\begin{equation}
    \Delta y = -\frac{\Delta W}{c^2} = \frac{\Delta C}{c^2} \,\mbox{,}
\end{equation}
for a gravity potential difference $\Delta W$, where $c$ is the speed of light.
Geopotential numbers $C = W_0 - W$ are frequently used to represent the gravity potential difference with respect to a conventional reference potential $W_0$.
The gravity potential $W$ combines the gravitational contribution and the centrifugal potential from Earth's rotation.

The gravity potential experienced at a fixed location near Earth's surface is inherently time-dependent.
The tidal potentials of the other celestial bodies and the solid Earth's response to them are usually the leading effects, reaching amplitudes up to about \qty{4}{\meter\squared\per\second\squared} \cite{voi16}.
Since the effect on the frequency ratios of distant atomic clocks is usually suppressed due to the absence of RRS variations with high spatial frequencies, previous remote clock comparisons \cite{lis16, rie20, lin25a, piz26} have often used static RRS corrections.
Yet, remote clock comparisons at the level of few \num{e-18} fractional uncertainty and below require -- or benefit from -- correcting the instantaneous RRS, as witnessed by an increasing number of studies that do so \cite{del17, 
tof26, hou26} and the recent observations of tidal RRS variations by optical lattice clocks \cite{hou26, sta26a, hou26a}.

The need for a more careful treatment of the RRS stems not only from the sampling of the short-period semidiurnal and diurnal tidal oscillations.
Some conventions for expressing static gravity potentials further do not include all tidal contributions to the time-averaged gravity potential that is experienced by the clocks.
While the fact that clocks, if averaged over time, are subject to mean-tide gravity potentials has been pointed out previously \cite{mae09, voi16, mae21}, awareness of this issue remains limited to date.
When combining static gravity potentials \cite{den17} with time-varying potential components \cite{voi16}, permanent-tide effects must further be handled consistently in order to obtain an accurate determination of the instantaneous gravity potential.
Lastly, the time-varying component of the gravity potential includes spectral components with oscillation periods that are comparable to or even exceed the typical duration of clock comparison campaigns, which are on the order of several weeks.
In this article, we revisit the permanent-tide conventions as well as time-varying tidal components and discuss the relevance for present and future clock comparisons.

\section{Permanent-tide conventions}
\begin{figure}[t]
    \centering
    \includegraphics{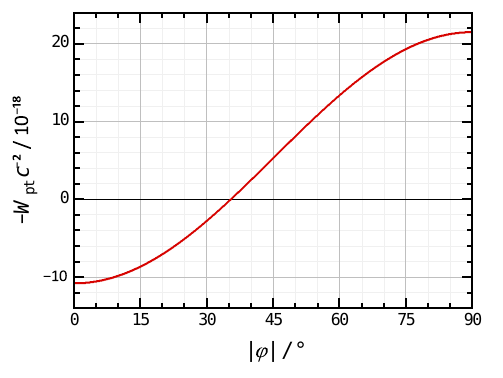}
    \caption{
        The RRS contribution due to the permanent part of the tidal potential $W_\mathrm{pt}$ over latitude $\varphi$.
    }
    \label{fig:RelRateShift}
\end{figure}

Tides on a celestial body are driven by the tidal potential, which is obtained by expanding the total gravitational potential of all external bodies about the body's centre of mass and retaining only the quadrupole and higher-order terms \cite{agn07}.
On Earth, the tidal potential -- sometimes referred to as the tide-generating potential in literature -- originates mainly from the Moon and the Sun.
On average, their masses are distributed in toroidal rings around the Earth, which causes a permanent part of the tidal potential, $W_\mathrm{pt}$. 
The permanent part depends mainly on the latitude of an Earth-fixed point near the surface \cite{ekm96, pou96, mae09, mae21}.
It can be approximated by a degree-2 zonal ($l = 2$, $m = 0$) potential, which takes the form \cite{ihd08, mae21, san21a}
\begin{equation}
    W_\mathrm{pt}(\varphi) \approx \left( 0.9722 - 2.8841 \sin^2\varphi - 0.0195 \sin^4\varphi \right) \,\mathrm{m}^2\,\mathrm{s}^{-2}
    \label{eq:w20}
\end{equation}
on the Geodetic Reference System 1980 (GRS80) reference ellipsoid, where $\varphi$ is the geodetic latitude (hereafter referred to as latitude). Figure~\ref{fig:RelRateShift} shows the resulting RRS contribution.
This expression is valid within \qty{0.003}{\meter^2.\second^{-2}} on Earth's land surface, which is mainly the error resulting from the omission of a small height-dependent term at high elevations \cite{san21a}.
Note that all potentials in this manuscript follow the geodetic sign convention, i.e., a potential increases toward the attracting mass.

The potential $W_\mathrm{pt}$ not only adds to the gravity potential of Earth, but also causes a permanent vertical deformation of the Earth's surface, which reduces the local potential change on the surface by $h \, W_\mathrm{pt}$, and a permanent redistribution of mass in the Earth's interior, which increases the potential change by $k \, W_\mathrm{pt}$, 
where $h$ and $k$ are Love numbers.
The resulting permanent potential change at a point is therefore given by $(1 - h + k) W_\mathrm{pt}$.

Different applications must take into account specific aspects of the interplay between the tidal potential and the shape of the Earth and thus adopt one of several permanent-tide conventions for static gravity potentials \cite{mae21, pet10}:

\begin{enumerate}
\item The \textit{tide-free (TF) convention} (also called non-tidal convention) refers to the gravity potential $W_\mathrm{TF}$ on a hypothetical rotating Earth in the absence of any external potentials and the Earth's response to them, fully removing permanent-tide effects.

\item The \textit{mean-tide (MT) convention} describes the net potential:
\begin{equation}
    W_\mathrm{MT} = W_\mathrm{TF} + \left[ 1 - (h - k) \right] W_\mathrm{pt}(\varphi) 
\end{equation}
It is the permanent-tide convention relevant for atomic clocks as it describes the mean gravity potentials experienced by them.

\item In the \textit{zero-tide (ZT) convention}, finally, $W_\mathrm{pt}$ itself is excluded but the effects of the Earth's response to $W_\mathrm{pt}$ are included:
\begin{equation}
    W_\mathrm{ZT} = W_\mathrm{TF} - (h - k) W_\mathrm{pt}(\varphi) = W_\mathrm{MT} - W_\mathrm{pt}(\varphi)
    \label{eq:zt-mt}
\end{equation}
\end{enumerate}

The International Association of Geodesy, IAG (1983), recommended using the zero-tide convention for the gravity potential on Earth \cite{iag84}.
However, several authors \cite{pou96, sac20, san21a} have pointed out that this recommendation is not being followed rigorously in practice.
The European Vertical Reference System (EVRS), for instance, employs the zero-tide convention \cite{ihd02, ihd08}, but its latest realisation, EVRF2019 \cite{sac20}, additionally provides the results in the mean-tide convention.
The European Gravimetric (Quasi)Geoids (EGG) \cite{den13, den15a} also use the zero-tide convention,
whereas the Earth Gravitational Model 2008 (EGM2008) \cite{pav12} employs the tide-free convention by construction.
In 2015, the IAG adopted the mean-tide convention for the future International Height Reference System (IHRS) \cite{iag15}, albeit computations will be carried out using another permanent-tide convention \cite{san21a, mae21}.

\section{From zero-tide- to mean-tide-based static RRS modelling}
Following the previous recommendation of IAG \cite{iag84}, geopotential numbers are frequently reported in the zero-tide \cite{den17} rather than the mean-tide convention.
In these cases, the zero-tide geopotential numbers $C_\mathrm{ZT}$ need to be converted to the equivalent mean-tide numbers $C_\mathrm{MT}$ by
\begin{equation}\label{eq:GeopTransformation}
    \frac{C_\mathrm{MT}}{c^2} = \frac{C_\mathrm{ZT}}{c^2} - \frac{W_\mathrm{pt}(\varphi)}{c^2}
\end{equation}
to determine the time-averaged RRS correctly.
The additional RRS contribution $-W_\mathrm{pt}/c^2$ ranges roughly from \mbox{$-1 \times 10^{-17}$} at the equator to \mbox{$+2 \times 10^{-17}$} at the poles, as shown in figure~\ref{fig:RelRateShift}.
Its slope is largest at mid-latitudes, where a latitudinal separation of only \qty{200}{\kilo\meter} leads to a variation of this RRS contribution by about \num{1e-18}.
Therefore, comparisons of distant clocks at uncertainties of few \num{e-18} and below must account for this RRS contribution if the latitudinal separation between the clocks is substantial.
Such comparisons are within current technological capabilities, as state-of-the-art optical atomic clocks have reached systematic uncertainties below \num{e-18} \cite{aep24, arn24, mar25, lin25c, zha26, jia26b, fil26}, and optical fibre links in Europe \cite{lis16, sch22a, cli22a, lin25a}, Japan \cite{aka20} and China \cite{che26, hou26} allow frequencies to be transferred across hundreds or thousands of kilometres at this level of uncertainty routinely.
Yet, the RRS contribution caused by $W_\mathrm{pt}$ has been overlooked by parts of the time and frequency metrology community to date.

\begin{table}[bt]
	\caption{
        \label{tab:PermTideRedshiftValues}
        Locations, latitudes $\varphi$, permanent parts of the tidal potential $W_\mathrm{pt}$ and corresponding RRS contributions $-W_\mathrm{pt}/c^2$ for selected institutes operating optical clocks in Europe.
    }
    \centering
	\begin{tabular}{llSSS}
        \hline
        \textbf{Institute} & \textbf{Location}  & \multicolumn{1}{l}{$\varphi$} & \multicolumn{1}{l}{$W_\mathrm{pt} / (\unit{\meter^2.\second^{-2}})$} & \multicolumn{1}{l}{$-W_\mathrm{pt} \, c^{-2} / 10^{-18}$} \\
        \hline
        VTT    & Espoo, FI        & \qty{60.18}{\degree} & -1.210 & 13.46 \\
        PTB    & Braunschweig, DE & \qty{52.30}{\degree} & -0.841 &  9.36 \\ 
        NPL    & Teddington, UK   & \qty{51.43}{\degree} & -0.798 &  8.88 \\ 
        LNE-OP & Paris, FR        & \qty{48.84}{\degree} & -0.669 &  7.44 \\ 
        MPQ    & Garching, DE     & \qty{48.26}{\degree} & -0.640 &  7.12 \\ 
        INRiM  & Torino, IT       & \qty{45.02}{\degree} & -0.475 &  5.29 \\ 
        \hline
	\end{tabular}
\end{table}

Previous inter-institute clock comparisons in Europe \cite{lis16, gro18a, rie20, gro24, lin25a, piz26} have used static values for the RRS based on zero-tide gravity potentials \cite{den17, rie20}.
These zero-tide values for the RRS need to be transformed to mean-tide values by subtracting $W_\mathrm{pt}/c^2$, see
Eq.~(\ref{eq:GeopTransformation}).
Table~\ref{tab:PermTideRedshiftValues} lists the values of $W_\mathrm{pt}$ and the corresponding RRS contributions for selected institutes operating optical clocks across Europe, which are all connected to the European optical fibre link network except for VTT.
Due to their high latitudes compared to many institutes in other parts of the world, the RRS contributions $-W_\mathrm{pt}/c^2$ are comparatively large in Europe.

Between institutes in table~\ref{tab:PermTideRedshiftValues} that are connected by fibre links, the resulting RRS contribution to remote clock comparison ranges from $\lesssim \num{5e-19}$ between PTB and NPL to $\gtrsim \num{4e-18}$ between PTB and INRiM.
For comparisons between PTB, NPL, LNE-OP and MPQ, the differential RRS contribution $-\Delta W_\mathrm{pt}/c^2$ is well within the uncertainties of the zero-tide RRS between two sites, $u(\Delta W_\mathrm{ZT}) / c^2 \gtrsim \num{3.3e-18}$ \cite{den17}.
For some other cases, it exceeds the stated RRS uncertainty, but remains well within overall measurement uncertainty of previous clock comparisons.
However, there are several optical clocks with systematic uncertainties close to \num{e-18} or below \cite{san19, tof24, hau25, nos25, fil26, daw26a} in the European link network.
Remote comparisons in the European network as well as in other networks with large latitudinal coverage at the \num{e-18} uncertainty level therefore require taking the RRS contribution from $W_\mathrm{pt}$ into account even if they use only static RRS estimates.

\section{Time-varying tidal corrections to mean-tide RRS}
\begin{figure}[t]
    \centering
    \includegraphics{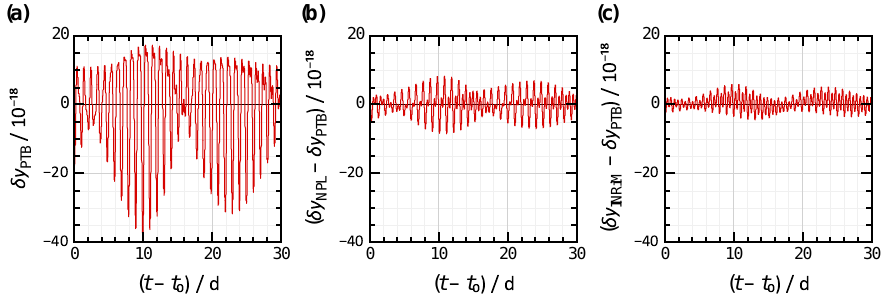}
    \caption{
        Time-varying tidal RRS component in January 2024 ($t_0 = \text{2024-01-01T00:00:00Z}$),
        (a) at PTB,
        (b) between NPL and PTB, and
        (c) between INRiM and PTB,
        as predicted by the tide model \cite{voi16}.
    }
    \label{fig:time-dependent-rrs-one-month-all}
\end{figure}

Also the time-varying part of the tidal potential may have to be considered, as it causes a time-varying tidal RRS component, $\delta y(t)$, with peak-to-peak variations of several $\num{e-17}$ for an Earth-fixed atomic clock.
Here, the time-varying tidal RRS component depends on the difference between the instantaneous ($C_\mathrm{inst}$) and mean-tide geopotential numbers:
\begin{equation}\label{eq:instRRS}
    \delta y(t) =\frac{C_\mathrm{inst}}{c^2} - \frac{C_\mathrm{MT}}{c^2}
\end{equation}
Its long-term time average is zero ($\left< \delta y(t) \right> = 0$).
However, this would not be the case if -- as may be done elsewhere -- $\delta y(t)$ were defined as the difference between the instantaneous RRS and the zero-tide or even tide-free RRS.
The data for $\delta y(t)$ used in the following is computed using the tide model of Ref.~\cite{voi16}, which includes -- in addition to the tidal potential -- the Earth's dynamic surface deformation and mass redistribution as well as minor contributions from ocean tidal loading, pole tides and length-of-day tides.
Figure~\ref{fig:time-dependent-rrs-one-month-all} (a) shows $\delta y(t)$ for a clock at PTB.\footnote{In this case, $\delta y(t)$ is the time-varying component of the RRS between a clock at a given location and a hypothetical clock at a time-independent gravity potential.}

\begin{figure}[t]
    \centering
    \includegraphics{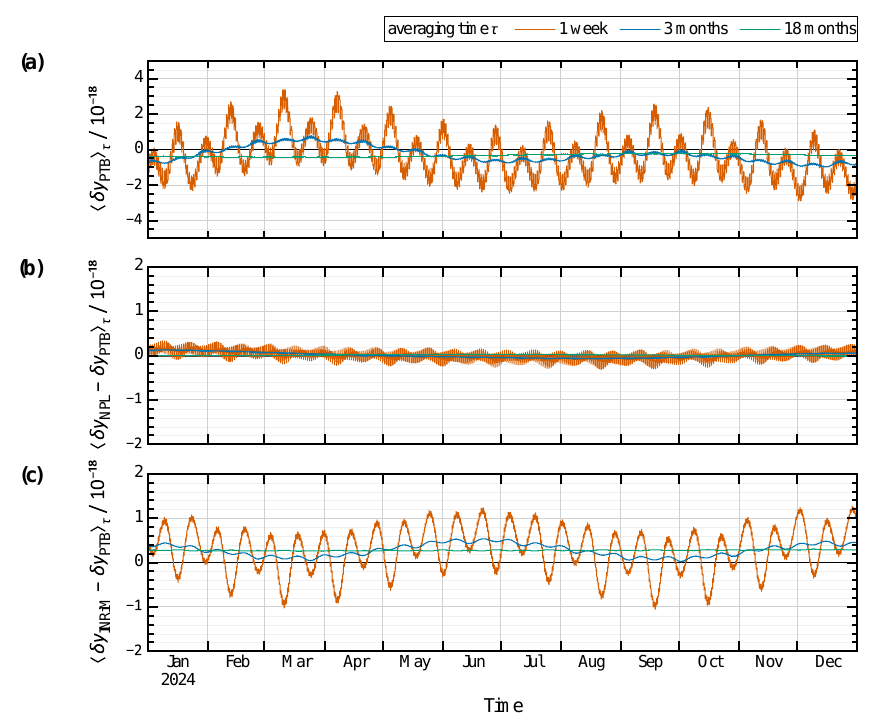}
    \caption{
        Long-period oscillations reflected in time averages of the time-varying tidal RRS component in 2024
        (a) at PTB,
        (b) between NPL and PTB, and
        (c) between INRiM and PTB.
        The curves represent centred moving averages of the relativistic redshifts predicted by the tide model \cite{voi16} (see figure~\ref{fig:time-dependent-rrs-one-month-all}) with averaging times $\tau$ of one week (orange), three months (blue) and 18 months (green), where one month is 30 days.
        A uniform average has been chosen because it reflects the measurement bias of a continuously operating clock.
    }
    \label{fig:time-dependent-rrs-one-year-long-period-only}
\end{figure}

The oscillation periods of the tidal constituents range from semidiurnal and diurnal (short periods) through fortnightly and monthly to multiple years (long periods).
Figure~\ref{fig:time-dependent-rrs-one-year-long-period-only}~(a) shows the contiguous centred time averages $\left< \delta y (t) \right>_\tau$ for averaging times $\tau$ ranging from one week to 18 months.
It reveals how long-period oscillations will affect the average frequency of even a continuously operating clock.

The differential effect of the time-varying potential components in comparisons of optical clocks is often much smaller than the effect on either clock because components with low spatial frequencies dominate.
In the following, we discuss NPL and INRiM as examples, which are separated from PTB mainly in longitude $\lambda$ and latitude $\varphi$, respectively:
$(\Delta\varphi, \Delta\lambda)_\text{PTB--NPL} \approx (\qty{1}{\degree}, \qty{11}{\degree})$ and $(\Delta\varphi, \Delta\lambda)_\text{PTB--INRiM} \approx (\qty{7}{\degree}, \qty{3}{\degree})$.
Figures~\ref{fig:time-dependent-rrs-one-month-all} (b,c) show the time-varying RRS components that a clock at NPL or INRiM experiences with respect to a clock at PTB.
Here, the peak-to-peak variations of the potential differences lead to changes of the RRS by about \num{e-17}.

Therefore, remote clock comparisons that reach fractional uncertainties of few \num{e-18} and below should be corrected for the time-dependent instantaneous RRS rather than only for the time average ${\Delta C_\mathrm{MT}}/{c^2}$.
Removing the time-dependent RRS as a background signal \cite{del17, tof26, hou26} eliminates excess instability at the characteristic time scales of the oscillations that would otherwise be observed in remote comparisons of high-stability optical clocks, and, more importantly, the bias from the sampling of the time-varying shift by the measurement.

This bias is not restricted to the aliasing of short-period oscillations, which may result from downtimes of the clocks;
latitudinal separation of the clocks also results in the presence of long-period oscillations in their time-varying RRS.
Figures~\ref{fig:time-dependent-rrs-one-year-long-period-only} (b,c) show time averages of the time-varying RRS component for the cases NPL--PTB and INRiM--PTB, to reveal the effect of the long-period oscillations.
Long-period RRS variations remain at the level of few \num{e-19} between NPL and PTB.
However, they are significantly greater between INRiM and PTB.
Here, fortnightly oscillations reach peak-to-peak variations up to about \num{2e-18} between spring tides (new and full Moons) and neap tides (first and third quarters of the Moon).
Monthly oscillations cause a noticeable modulation of the minimum RRS during spring tides by nearly \num{1e-18} for the period shown in figure~\ref{fig:time-dependent-rrs-one-year-long-period-only}.
The time-varying RRS further contains oscillations with periods that are well beyond the duration of many present-day clock comparison campaigns.
Here, these range from a semiannual oscillation with a peak-to-peak amplitude of about \num{5e-19} to a quasi-static offset of approximately \num{3e-19} from multi-year oscillations (see Ref.~\cite{agn07} for details on the tidal frequencies and amplitudes).

Although the effects from long-period oscillations are smaller in magnitude than the permanent-tide term $\Delta W_\mathrm{pt}/c^2$ discussed in the previous section, clock comparisons across latitudinal distances of several hundred kilometres at uncertainties of \num{e-18} must be corrected for the time-dependent RRS between clocks rather than only its time-averaged value, even for continuous comparisons of more than a week.
To introduce these time-dependent RRS into a geographically large optical clock network, the groups operating the atomic clocks must choose a common model and compute the instantaneous gravity potential for all measurement periods.

\section{Summary and outlook}
We have shown that correctly accounting for the tidal contributions to the RRS of atomic clocks is essential for comparisons of distant atomic clocks at the \num{e-18} level, in particular for large latitudinal separations.
Previous clock comparisons via optical fibre links in Europe \cite{lis16, gro18a, rie20, gro24, lin25a, piz26} did not include the permanent part of the tidal potential nor corrections for the time-varying potential component, but their results remain essentially unaffected because the additional RRS contributions are well within the overall measurement uncertainties.

While we focus on comparisons of distant clocks in this work, the issue of tidal gravity potentials will also concern timescales such as the International Atomic Time (TAI), on which the Coordinated Universal Time (UTC) is based.
Rate corrections due to the permanent part of the tidal potential are well below the uncertainties of TAI contributions by current primary \cite{wey18, bea20} and secondary frequency standards. 
They are, however, well above the uncertainties of optical clocks.
Hence, these considerations are relevant to correctly fulfil the mandatory criterion given in the roadmap for a redefinition of the SI second \cite{dim24} for the knowledge of the local geopotential.

We suggest to base the description of the RRS of clocks on mean-tide geopotential numbers.
Time-dependent corrections should be added \cite{tof26, hou26}, even though the average may be small for comparisons across longitudinal baselines. 
Since clocks and their comparisons sample the instantaneous gravity potential, 
chronometric levelling \cite{tak16, gro18a, gro24, icon24} is equally subject to the time-varying component, including in particular long-period oscillations for baselines with a large latitudinal extent.

\section*{Acknowledgments}
We thank Heiner Denker for helpful discussions and for providing the time-varying tidal gravity potential data, and Stefan Weyers for careful reading and suggestions on the manuscript.
We acknowledge support by the German Research Foundation (DFG) under Germany’s Excellence Strategy -- EXC-2123/2 QuantumFrontiers -- Project-ID 390837967; by FOR~5456 Project-ID 490990195;
by the Max Planck–RIKEN–PTB Center for Time, Constants and Fundamental Symmetries; and by Qu-Test. Qu-Test has received funding from the European Union's Horizon Europe under Grant Agreement number 101113901.

\input{main.bbl}

\end{document}

%% file: main.bbl
\providecommand{\newblock}{}